\documentclass[11pt,letterpaper]{article}
\usepackage[hmargin=0.96in,vmargin=0.9in,footskip=28pt]{geometry}
\usepackage{lmodern}
\usepackage{amsmath,amssymb,amsthm,booktabs}
\usepackage{xcolor}
\usepackage{tikz}
\usepackage{algorithm}
\usepackage[noend]{algpseudocode}
\definecolor{link}{RGB}{14,75,96}
\usepackage[colorlinks,allcolors=link,bookmarksnumbered=true]{hyperref}
\hypersetup{
  pdfauthor={Chenglin Fan and Mingyu Kang},
  pdftitle={A Constant Approximation in Deterministic O(n log n) Time for Maximum Independent Set of Rectangles}}
\newtheorem{theorem}{Theorem}
\newtheorem{lemma}[theorem]{Lemma}

\newcommand{\proofpart}[1]{\par\smallskip\noindent\textbf{#1}\enspace\ignorespaces}
\newcommand{\examplepart}[1]{\par\smallskip\noindent\textbf{Example (#1).}\enspace\ignorespaces}
\newcommand{\ex}[1]{\mathsf{#1}}
\newcommand{\E}{\mathbb E}
\newcommand{\OPT}{\mathrm{OPT}}
\newcommand{\ALG}{\mathrm{ALG}}
\algrenewcommand{\algorithmicrequire}{\textbf{Input:}}
\algrenewcommand{\algorithmicensure}{\textbf{Output:}}

\title{A Constant Approximation in Deterministic $O(n\log n)$ Time\\for Maximum Independent Set of Rectangles}
\author{Chenglin Fan\thanks{Seoul National University.} \and Mingyu Kang\footnotemark[1]}
\date{}

\begin{document}
\maketitle
\begin{abstract}
Given $n$ axis-parallel rectangles, we seek a largest pairwise disjoint
subfamily. Bhore and Chan (SODA 2025) gave a constant
approximation in $O_\varepsilon(n^{1+\varepsilon})$ time for every
fixed $\varepsilon>0$.

We give a deterministic $1280$-approximation in $O(n\log n)$ time.
In our model, any algorithm that always returns an independent set
and achieves a constant approximation in expectation requires
$\Omega(n\log n)$ worst-case expected time, even on unit squares.
\end{abstract}

\section{Introduction}\label{sec:intro}
In interval scheduling, repeatedly taking the first interval to finish and deleting all intervals it meets is optimal~\cite[Section~15.1]{CLRS}.
In the plane, the rectangle with the leftmost right edge may meet $n-1$ disjoint horizontal strips.
The same rule can return one rectangle when the optimum is $n-1$.
Does sorting time still suffice for a constant approximation?

In \emph{Maximum Independent Set of Rectangles} (MISR), we seek a largest pairwise disjoint subfamily of
$n\ge1$ labeled, unweighted, closed axis-parallel rectangles with real coordinates.
We allow ties, repetitions and zero side lengths. Touching counts as intersection.
We return the indices of the selected rectangles. Write $\OPT$ for the maximum size and $\ALG$ for the number returned.
A $c$-approximation guarantees $\ALG\ge\OPT/c$ on every input. In expectation the guarantee applies to the mean over the algorithm's random bits.

\subsection{Previous work}
MISR is NP-hard~\cite{FPT}. Agarwal, van Kreveld and Suri~\cite{AKS} gave an $O(\log n)$ approximation in $O(n\log n)$ time.
Subsequent work improved the factor and brought the time for a constant approximation closer to sorting time (Table~\ref{tab:results}).

\proofpart{Approximation factor.}
Adamaszek and Wiese~\cite{AW} gave a quasi-polynomial time approximation scheme for weighted rectangles.
In polynomial time Chalermsook and Chuzhoy~\cite{CC} achieved $O(\log\log n)$ for unweighted rectangles
and Chalermsook and Walczak~\cite{CW} extended this to weights. Mitchell~\cite{Mitchell} gave the first polynomial-time constant approximation for unweighted rectangles.
G\'alvez et al.~\cite{GKMMPW3,GKMMPW} improved the factor to $3$ and then $2+\varepsilon$.
Gajjala et al.~\cite{GKRR} matched the latter for weighted rectangles.
Kisfaludi-Bak~\cite{KB} proposes a deterministic PTAS for nonnegative integer weights with unit-cost additions and comparisons of weight sums.

\proofpart{Running time.}
Bhore and Chan~\cite[Theorems~3.2 and~A.4]{BC} obtain a constant approximation in $O_\varepsilon(n^{1+\varepsilon})$ time.
In $n\log^{O(1)}n$ time they estimate $\OPT$ within a constant factor with high probability without returning a set.

\proofpart{Depth.}
A bound on the number of rectangles through any point guarantees a large disjoint set.
Zerbib~\cite[Theorem~2]{Zerbib} proved that $r$ rectangles of depth $D$ contain $\Omega(r/D)$ disjoint rectangles.
Keller and Zerbib~\cite{KZ} give an explicit constant and Basu Roy~\cite{BR} improves it by fractional coloring.
Govindarajan and Sreesankar~\cite{GS} use a related bound to approximate the minimum number of points meeting all rectangles.
We build on Zerbib's proof and the analysis of crossings by Gajjala et al.~\cite{GKRR}.

\subsection{Our results}
We show that sorting time suffices to return a set and is necessary even if the output may be unsorted.
\begin{theorem}\label{thm:main}
There is a deterministic $1280$-approximation for MISR in $O(n\log n)$ time.
\end{theorem}
\noindent We obtain at least $Q/1280$ rectangles for the fractional optimum $Q$ of Section~\ref{sec:prelim}.
The time includes preprocessing and hides a large constant. Our algorithm only compares endpoints.
The lower bound also allows real arithmetic.
\begin{theorem}\label{thm:lower}
In the model of Section~\ref{sec:prelim}, any algorithm that always returns an independent set and achieves
a constant approximation in expectation requires $\Omega(n\log n)$ worst-case expected time, even on unit squares.
\end{theorem}
\begin{center}\small\refstepcounter{table}\label{tab:results}
\begin{tabular*}{\linewidth}{@{\extracolsep{\fill}}lcc@{}}
\toprule
Algorithm & Approximation factor & Running time\\
\midrule
Agarwal et al.~\cite{AKS} & $O(\log n)$ & $O(n\log n)$\\
G\'alvez et al.~\cite{GKMMPW} & $2+\varepsilon$ & polynomial\\
Kisfaludi-Bak~\cite{KB} & $1+\varepsilon$ & polynomial\\
Bhore and Chan~\cite{BC} & $O(1/\varepsilon^2)$ & $O_\varepsilon(n^{1+\varepsilon})$\\
This paper & $1280$ & $O(n\log n)$\\
\bottomrule
\end{tabular*}
\smallskip\par\raggedright
\textbf{Table \thetable.} Algorithms returning a set for unweighted MISR with fixed $0<\varepsilon<1$.
We use error $\varepsilon/(1+\varepsilon)$ for Kisfaludi-Bak and rescale Bhore and Chan's exponent parameter by a constant.
\end{center}

\subsection{Technical overview}
The first step makes the depth bound useful. If half the rectangles coincide and the rest are isolated,
then $n/D=2$ but $\OPT=n/2+1$. Let the coincident rectangles share one unit and give each isolated rectangle a full unit.
A fractional packing generalizes this idea. We turn the weights into $r=O(n)$ copies of depth $D=O(\log n)$
so that $r/D$ stays close to the fractional optimum.

The second step controls how many candidates a greedy choice can block. Even at depth two a grid of strips
can have quadratically many crossings. We assign the vertical copy a lower level at every crossing without listing the pairs.
We use these levels to compare several orders and run greedy selection only once.

\section{Preliminaries}\label{sec:prelim}
Our goal is to give the greedy algorithm many copies while keeping the depth small.
A sweep computes how much weight each rectangle can carry. Rounding turns this weight into a copy count.
We follow these steps on the six rectangles of Figure~\ref{fig:example}.

\subsection{Notation and computational model}
Write $R=X_R\times Y_R$ for a rectangle with projections $X_R,Y_R$. A corner pairs one endpoint from each axis.
Equal coordinates share a rank in sorted order until we explicitly break ties.
Depth counts rectangles through a point, including repetitions, and takes the maximum over points.
Weighted depth uses the sum of weights instead.

\proofpart{Model.}
Return the only index if $n=1$. Set $B=\lceil\log_2(2n)\rceil$ and use natural logarithms unless specified.
Indexed access, independent fair bits and arithmetic on $\Theta(B)$-bit words, including multiplication,
integer division and remainders, cost unit time. The lower bound permits real constants, integer-to-real conversion
and unit-cost real arithmetic ($+,-,\times,/$ with nonzero divisors). Reals affect integers and addresses only through comparisons.
Use index order to break unspecified ties.

\proofpart{Fractional packing.}
A packing assigns a weight $x_R$ to each input rectangle, with a unit budget at each point.
Its optimum is
\[
 Q=\max\bigg\{\sum_R x_R:\ x_R\ge0,\quad\sum_{R\ni v}x_R\le1\quad\text{for every point }v\bigg\}\ge\OPT .
\]
Every disjoint set gives a feasible packing by assigning its members weight one and all others zero.
The rectangles through a point also contain the pair of largest left and bottom coordinates, so the finite grid of endpoint pairs suffices.
We never construct it.

\begin{center}\refstepcounter{figure}\label{fig:example}\small
\centering
\definecolor{verticaledge}{HTML}{245A7B}
\definecolor{horizontaledge}{HTML}{99491F}
\definecolor{sweepline}{HTML}{27313E}
\definecolor{axisink}{HTML}{495560}
\begin{minipage}[c]{.54\linewidth}
\centering
\begin{tikzpicture}[x=.331cm,y=.331cm,line width=.72pt,
  every node/.style={inner sep=0pt},font=\small]
% The left edge of E coincides with the y-axis, and its bottom edge
% connects the y=4 tick to the query point. Draw the axes first.
\begin{scope}[draw=axisink,text=axisink,line width=.45pt,>=stealth,
              every node/.style={font=\footnotesize,inner sep=1.5pt}]
  \draw[->] (0,0) -- (24.35,0) node[right] {$x$};
  \draw[->] (0,0) -- (0,16.35) node[above] {$y$};
  \node[below left] at (0,0) {$0$};
  \foreach \x in {4,23}
    \draw (\x,0) -- ++(0,-.27) node[below] {$\x$};
  \foreach \y in {4,15}
    \draw (0,\y) -- ++(-.27,0) node[left] {$\y$};
\end{scope}
% Keep the five overlaps visible, including the one between D and E.
\foreach \a/\b/\c/\d in {3/2/5/15,13/1/15/14,20/3/23/12}
  \fill[fill=verticaledge!16] (\a,\b) rectangle (\c,\d);
\foreach \a/\b/\c/\d in {1/11/17/13,8/5/18/8,0/4/10/7}
  \fill[fill=orange!80!horizontaledge,fill opacity=.20] (\a,\b) rectangle (\c,\d);
\foreach \a/\b/\c/\d in {3/2/5/15,13/1/15/14,20/3/23/12}
  \draw[verticaledge] (\a,\b) rectangle (\c,\d);
\foreach \a/\b/\c/\d in {1/11/17/13,8/5/18/8,0/4/10/7}
  \draw[horizontaledge] (\a,\b) rectangle (\c,\d);
% Leave space for the A label without covering its fill.
\draw[sweepline,line width=.6pt,dash pattern=on 2.1pt off 1.7pt]
  (4,0)--(4,8.35) (4,9.65)--(4,15.9);
\fill[sweepline] (4,4) circle[radius=1.72pt];
\foreach \x/\y/\name in {4/9/A,14/9.5/C,21.5/7.5/F}
  \node[text=verticaledge,font=\small\sffamily\bfseries] at (\x,\y) {\name};
\foreach \x/\y/\name in {9/12/B,16.5/6.5/D,1.5/5.5/E}
  \node[text=horizontaledge,font=\small\sffamily\bfseries] at (\x,\y) {\name};
\end{tikzpicture}
\end{minipage}\hfill
\begin{minipage}[c]{.44\linewidth}
\centering\small
\renewcommand{\arraystretch}{1.45}
\begin{tabular}{@{}cccc@{}}
\toprule
$R$ & $X_R$ & $Y_R$ & Optimal $x_R^*$\\
\midrule
\textcolor{verticaledge}{\textsf{\textbf{A}}} & $[3,5]$ & $[2,15]$ & $1/2$\\
\textcolor{horizontaledge}{\textsf{\textbf{B}}} & $[1,17]$ & $[11,13]$ & $1/2$\\
\textcolor{verticaledge}{\textsf{\textbf{C}}} & $[13,15]$ & $[1,14]$ & $1/2$\\
\textcolor{horizontaledge}{\textsf{\textbf{D}}} & $[8,18]$ & $[5,8]$ & $1/2$\\
\textcolor{horizontaledge}{\textsf{\textbf{E}}} & $[0,10]$ & $[4,7]$ & $1/2$\\
\textcolor{verticaledge}{\textsf{\textbf{F}}} & $[20,23]$ & $[3,12]$ & $1$\\
\bottomrule
\end{tabular}
\end{minipage}
\par\smallskip\textbf{Figure \thefigure.} The sweep line $x=4$ meets $\ex A,\ex B,\ex E$.
Only $\ex A$ and $\ex E$ cover the marked point $(4,4)$.
\end{center}

\proofpart{The running example.}
In Figure~\ref{fig:example} the only intersections form the cycle $\ex A\ex B\ex C\ex D\ex E\ex A$.
At most two cycle members can be chosen, so $\ex A,\ex C,\ex F$ attain $\OPT=3$.
Adding the five edge constraints counts every cycle weight twice. Thus the cycle contributes at most $5/2$
and the displayed weights attain $Q=7/2$.

\subsection{Segment trees for line sweeps}\label{sub:exact-tree}
A sweep finds the most heavily covered point without checking every pair of endpoints.
Move a vertical line from left to right, storing the $y$-intervals of active rectangles in a segment tree.
At ties process starts, queries and ends in that order. At $x=4$ in Figure~\ref{fig:example} the active intervals are
$[2,15],[11,13],[4,7]$. A query at $y=4$ reports $\ex A,\ex E$ since the bottom edge counts.

A binary tree adds or removes an interval in $O(B)$ time and reports the rectangles at any
point in $O(B)$ time plus the output size. Repeated sweeps need faster updates.
Appendix~\ref{app:pack} gives the details.

\section{The approximation algorithm}\label{sec:selection}
Algorithm~\ref{alg:main} computes a fractional packing, rounds it to copies and selects disjoint copies greedily.
We first explain the selection rule. Section~\ref{sec:fractional} proves the guarantees for the first two steps.

\begin{algorithm}[H]
\caption{Selecting disjoint rectangles}\label{alg:main}
\begin{algorithmic}[1]
\Require Indexed rectangles $\mathcal F$ \hfill $\delta=2^{-16}$
\State $x\gets\Call{FractionalPacking}{\mathcal F,\delta}$ \hfill \S\ref{sub:fractional}
\State $\mathcal R\gets\Call{MakeCopies}{\mathcal F,x,\delta}$ \hfill \S\ref{sub:copies}
\State $(\mathcal R,D)\gets\Call{RankAndFindDepth}{\mathcal R}$ \hfill \S\ref{sec:reduction}
\State $\mathcal S\gets\Call{SelectAtBoundedDepth}{\mathcal R,D}$ \hfill \S\ref{sec:shallow-geometry}
\State \Return $\Call{Indices}{\mathcal S}$
\end{algorithmic}
\end{algorithm}

\subsection{Reduction to bounded depth}\label{sec:reduction}
If a common multiplier $A$ makes all $Ax_R$ integral, that many copies of each $R$ give
$D\le A$ and $r/D\ge\sum_R x_R$. Rounding preserves most of this ratio with $O(n)$ copies.

\begin{lemma}\label{lem:reduction}
For fixed $\delta=2^{-b}$ with integer $b\ge4$, steps 1 and 2 take deterministic $O_\delta(nB)$ time
and produce $r=O_\delta(n)$ copies of depth $1\le D=O_\delta(B)$ with $r/D\ge(1-15\delta)Q$.
No copy properly contains another.
\end{lemma}
Rank endpoints on each axis, breaking ties by type (lower first), then by copy number.
This preserves intersections and hence depth, since pairwise intersecting rectangles share a point.
Strict inequalities persist, and identical copies have both ends in the same order, ruling out containment.
A sweep gives $D$.

\examplepart{Figure~\ref{fig:example}}
For $\delta=1/16$ the approximate packing of Section~\ref{sec:fractional} gives $13$ copies per cycle member
and $26$ of $\ex F$. Thus $r=91$, $D=26$ and $r/D=7/2$.

\subsection{Selection at bounded depth}\label{sec:shallow-geometry}
We now use only the ranked copies. If $D=1$ take them all. Otherwise we seek $r/(1279D)$
selections in one greedy scan. Each copy gets one unit of weight to split among candidates at different scales.

\proofpart{The greedy rule.}
Let $\lambda_i$ bound candidate $i$'s weight $p_i$ plus that of all later candidates it meets,
including those for the same copy. Keep candidates with $\lambda_i\le t$ for a cutoff $t>0$
and let $\omega(t)$ be their total weight. Accept each retained copy disjoint from earlier selections.
Charging each rejection to the first selection it meets gives at most $t$ per selection including itself,
hence at least $\omega(t)/t$ selections. We need an order and a cutoff that make this ratio large.

\subsubsection{Levels and witnesses}\label{sub:levels}
Levels order crossings without listing them. A copy $H$ \emph{spans} $T$ vertically if they meet
and $Y_T\subsetneq Y_H$. If also $X_H\subsetneq X_T$, then $H$ crosses $T$ vertically
and $T$ crosses $H$ horizontally. Exchange axes for horizontal spans.

Process copies by decreasing top edge, so every vertical span of $R$ already has a level.
Let $v_R(m)$ be the maximum number of such spans below level $m$ covering a common $x\in X_R$.

Start at $[a,b)=[0,N)$ with $N$ the least power of two at least $D$.
At $m=(a+b)/2$ keep the right half if $v_R(m)\ge m$, the left otherwise.
At width one assign level $\sigma(R)=a$. Since $v_R(0)=0$ and $v_R(N)<D$, the search maintains
$v_R(a)\ge a$ and $v_R(b)<b$, giving $\sigma(R)<D$.
Maximizing over $x$ at each split permits a single sweep~\cite[cf.\ Lemmas~6--7]{Zerbib}.

\examplepart{Levels}
Copies of $\ex A,\ex C,\ex F$ have level zero. Since $\ex A,\ex C$ cross $\ex B$ on disjoint
$x$-ranges, the maximum for each $\ex B$ copy is $13$ at all five pivots $16,8,12,14,13$.
Copies of $\ex B,\ex D,\ex E$ get level $13$.

\proofpart{Witnesses.}
Call $[0,N)$ and its successive halves \emph{cells}. For every vertical crossing $H$ of $T$
with $\sigma(H)$ in a cell $I=[a,b)$, choose $x\in X_H$ attaining $v_H(a)$.
This \emph{witness} for $T$ in $I$ certifies that lower levels already occupy at least $a$ places.

\begin{lemma}\label{lem:levels}
A vertical crossing $H$ of $T$ has $\sigma(H)<\sigma(T)$.
At a witness for $T$ in $I$, at most $\sigma(T)-a$ vertical spans of $T$ have levels from $a$ through $\sigma(T)$.
If $\sigma(T)\in I$, fewer than $b-a$ vertical spans there have levels in $I$.
\end{lemma}
\begin{proof}
Every vertical span of $H$ at $x\in X_H$ also spans $T$ there. Thus $v_T\ge v_H$,
so only $T$ can go right at the first differing split.
At a common final level $s$, counting $H$ too gives $s\ge v_T(s+1)\ge v_H(s)+1>s$.
At the witness subtract at least $v_H(a)\ge a$ lower spans from $v_T(\sigma(T)+1)\le\sigma(T)$,
or from $v_T(b)<b$ when $T$ visited $I$.
\end{proof}

\noindent\refstepcounter{figure}\label{fig:witness}\begin{minipage}[c]{.51\linewidth}\centering%
% Seven rectangles in general position. Solid probes mark the chosen witnesses.
\begin{tikzpicture}[x=.705cm,y=.212cm,line width=.7pt,
  every node/.style={font=\footnotesize,inner sep=0pt}]
\definecolor{wH}{HTML}{245A7B}
\definecolor{wU}{HTML}{24746C}
\definecolor{wT}{HTML}{99491F}
\definecolor{wInk}{HTML}{27313E}
\foreach \a/\b/\c/\d in {1/2/7/9,5/3/11/10}
  \fill[wH,fill opacity=.15] (\a,\b) rectangle (\c,\d);
\foreach \a/\b/\c/\d in {2/0/4/12,8/1/10/11,2.5/-1/3.5/13,8.5/-2/9.5/14}
  \fill[wU,fill opacity=.15] (\a,\b) rectangle (\c,\d);
\fill[orange,fill opacity=.22] (0,5) rectangle (12,7);
\foreach \a/\b/\c/\d in {1/2/7/9,5/3/11/10}
  \draw[wH] (\a,\b) rectangle (\c,\d);
\foreach \a/\b/\c/\d in {2/0/4/12,8/1/10/11,2.5/-1/3.5/13,8.5/-2/9.5/14}
  \draw[wU] (\a,\b) rectangle (\c,\d);
\draw[wT] (0,5) rectangle (12,7);
\node[text=wT] at (.5,6) {$T$};
\node[text=wH] at (1.5,3.5) {$H_1$};
\node[text=wH] at (10.5,8.5) {$H_2$};
\node[text=wU] at (3,10.5) {$V_1$};
\node[text=wU] at (9,12.5) {$V_2$};
\node[text=wU,anchor=east] at (1.83,11) {$U_1$};
\node[text=wU,anchor=west] at (10.17,11.35) {$U_2$};
\foreach \x in {3,6,9}{
  \draw[wInk,line width=.56pt,dash pattern=on 2pt off 1.6pt] (\x,-2.65) -- (\x,8.3);
  \node[below,text=wInk] at (\x,-2.98) {$x=\x$};
}
\foreach \x in {3,9}
  \filldraw[fill=wInk,draw=white,line width=.5pt] (\x,6) circle[radius=2.2pt];
\draw[wInk,fill=white,line width=.85pt] (6,6) circle[radius=1.95pt];
\end{tikzpicture}%
\end{minipage}\hfill
\begin{minipage}[c]{.475\linewidth}\small
\textbf{Figure \thefigure.} Why the witness matters.
Here $D=N=4$. The two $V$'s have level zero and the two $U$'s level one.
At pivots $2,3$ each $H$ gives counts $2,2$ and $T$ gives $2,3$.
Thus $\sigma(H_j)=2$ and $\sigma(T)=3$.

For $I=[2,4)$ choose witnesses $3$ and $9$. At either one, $U_j,V_j$ already occupy two of the three places,
leaving room for one $H$. At $6$ neither lower level contributes and both $H$'s occur.
\end{minipage}\par

\subsubsection{Assigning removal scales}\label{sub:removal}
Copies at nearby levels can cover the same point. We test successively smaller cells for crowding.
Removal fixes a copy's scale and ends its tests, leaving it eligible for selection.

Start with all copies. Halve $W$ from $N$ to $2$, skipping $W>D/7$.
For each remaining $H$ test the width-$h$ cell containing $\sigma(H)$, where $h=W/2$.
Test the half containing that level and any outer quarter containing it. Use only integral widths.

In a tested cell of width $b$, count remaining copies through a point of $H$ that meet its top,
and separately those meeting its bottom. Count $H$ in both.
Remove $H$ only if both counts reach $\tau=2(h+b)$ together, and always if both reach
$\tau+2\lfloor W/3200\rfloor$ together. This slack speeds up the test.
Remove all successes simultaneously, set $s(H)=W$ and mark both ends of $X_H$ at a successful height $y_H$.
Give survivors scale one. Thus $\mathcal R_W=\{H:s(H)\le W\}$ is the family present as scale $W$ begins.

\examplepart{Removal}
In Figure~\ref{fig:example} only $W=2$ is tested. At a common point the $j$th copy of $\ex A$
has $14-j$ top and $j$ bottom contacts. Copies $4$ through $10$ meet both thresholds of four
and receive marks. The rest pass to scale one.

\begin{lemma}\label{lem:local-depth}
In $\mathcal R_w$ the depth in any level interval of length $w$ is at most $Kw$, where $K=14.005$.
If $2w\le D/7$, a width-$w$ cell has depth at most $(K-6)w$ and any interval of length $w/2$
has depth at most $(K-3)w$.
\end{lemma}
A sweep finds vertical crossings $H$ of $T$ whose marks lie in $T$, exactly those with $y_H\in Y_T$.
Each missed crossing at nearby levels covers an extreme witness of one of a few cells~\cite[Lemma~7]{Zerbib}.
Appendix~\ref{app:geo} uses Lemma~\ref{lem:levels} to bound their number.

\begin{lemma}\label{lem:exceptional}
For $W>1$ at most $3W$ vertical crossings $H$ of a given $T$ have
$s(H)=W$, $\sigma(T)-\sigma(H)\le W/2$ and $y_H\notin Y_T$.
\end{lemma}

\subsubsection{Distributing weight across scales}\label{sub:portions}
A candidate may block many others at larger scales. We split each copy's unit according to this risk~\cite{Zerbib}.
A portion on $S$ has scale $W$ and sign $e=\pm1$. A shift $u$ admits it if
$e(u-\sigma(S))/W\in\mathcal B=(0.1001,0.4)$. Thus the $+$ band lies below $u$ and the $-$ band above.
All decimals are exact.

\proofpart{Spans.}
If $S$ spans $T$ vertically, $X_T$ contains at least one endpoint of $X_S$ since $S$ cannot contain $T$.
With both, they cross. The same holds horizontally with the axes exchanged.

\begin{center}\small
\begin{minipage}[t]{.497\linewidth}\centering
\refstepcounter{figure}\label{fig:marks}
\definecolor{spanblue}{HTML}{245A7B}
\definecolor{targetbrown}{HTML}{99491F}
\definecolor{pointink}{HTML}{222E3A}
\begin{tikzpicture}[x=.339cm,y=.385cm,font=\footnotesize,
  every node/.style={inner sep=0pt},line width=.75pt]
  % Only X_S and the height of the marked segment change.
  \foreach \shift/\lft/\rgt/\htm/\title in
    {0/-.85/2.35/1.75/{One mark in $T$},8.5/1.40/3.9/1.75/{Both marks in $T$},16.5/1.40/3.9/2.94/{Neither mark in $T$}} {
    \begin{scope}[shift={(\shift,0)}]
      \fill[spanblue!14] (\lft,0) rectangle (\rgt,3.5);
      \fill[orange!80!targetbrown,fill opacity=.20] (0,1) rectangle (6,2.5);
      \draw[spanblue] (\lft,0) rectangle (\rgt,3.5);
      \draw[targetbrown] (0,1) rectangle (6,2.5);
      \node[text=spanblue] at ({(\lft+\rgt)/2},.5) {$S$};
      \node[text=targetbrown] at (5.32,1.75) {$T$};
      \draw[pointink,dash pattern=on 2.1pt off 1.7pt,line width=.65pt] (\lft,\htm) -- (\rgt,\htm);
      \foreach \xx in {\lft,\rgt} \fill[pointink] (\xx,\htm) circle[radius=1.5pt];
      \node at (3,-.71) {\title};
    \end{scope}
  }
\end{tikzpicture}
\par\smallskip\raggedright
\textbf{Figure \thefigure.} A vertical span can put one, both or neither of its marks in $T$.
\end{minipage}\hfill
\begin{minipage}[t]{.487\linewidth}\centering
\refstepcounter{figure}\label{fig:multiplicity}
\definecolor{spanblue}{HTML}{245A7B}
\definecolor{targetbrown}{HTML}{99491F}
\definecolor{via}{HTML}{156357}
\begin{tikzpicture}[x=.305cm,y=.209cm,font=\footnotesize,
    every node/.style={inner sep=0pt},line width=.78pt]
  \foreach \shift/\lft/\rgt/\xa/\xb/\xlabel/\xs in
      {0/-1/3/2.25/5.50/4.65/.00,14.5/3/7/6.25/8.6/7.8/5} {
    \begin{scope}[shift={(\shift,0)}]
      \fill[spanblue!14] (\lft,0) rectangle (\rgt,8);
      \fill[orange!80!targetbrown,fill opacity=.20] (0,3) rectangle (10,5);
      \draw[spanblue] (\lft,0) rectangle (\rgt,8);
      \draw[targetbrown] (0,3) rectangle (10,5);
      \draw[via,dash pattern=on 3pt off 1.6pt]
        (.5,1.6) rectangle (3.75,6.5) (\xa,.8) rectangle (\xb,7.25);
      \draw[black!65,line width=.45pt] (-1.4,4) -- (8.89,4);
      \node at (-1.84,4) {$y$};
      \node[text=targetbrown] at (9.36,4) {$T$};
      \node[text=spanblue] at (\xs,.92) {$S$};
      \node[text=via] at (1.34,5.74) {$R_1$};
      \node[text=via] at (\xlabel,6.13) {$R_2$};
      \foreach \xx in {\lft,\rgt} {
        \ifdim \xx pt>0pt
          \draw[black,fill=white,line width=.92pt] (\xx,4) circle[radius=1.65pt];
        \fi
      }
    \end{scope}
  }
\end{tikzpicture}
\par\smallskip\raggedright
\textbf{Figure \thefigure.} Each dashed $R$ crosses $T$, is spanned by $S$ and covers a circled point.
\end{minipage}
\end{center}

\proofpart{Which portions can compete?}
If $T$ qualifies at scale $W/16$ or smaller, then $|u-\sigma(T)|\le W/40$.
We can therefore replace $u$ by $\sigma(T)$ by widening the band to $[0.0751,0.425]$.
To process targets together, divide $[0,N)$ into half-open buckets of width $W/10000$.
A scale-$W$ portion is \emph{relevant} to $T$ if $e(z-\sigma(S))/W$ lies in the widened band
for some $z$ in the closure of $T$'s bucket. Its signed gap $e(\sigma(T)-\sigma(S))$ lies in $[0.075W,0.426W]$.

\proofpart{Splitting the unit.}
Process scales $w$ downwards. For $T\in\mathcal R_w$ sum relevant portions of \emph{either sign}
at $W=16w$ (zero if $W>N$). Use $b_W^+(T)$ for vertical spans and $b_W^-(T)$ for horizontal spans.
Omit marked bases with $y_S\in Y_T$ from $b_W^+(T)$ since we count their marks directly (Figure~\ref{fig:marks}).

At $w$ reserve two \emph{transfers} from the same remaining weight on $T$, taking fractions
\begin{equation}\label{eq:portions}
 \frac{b_W^+(T)}{42W}\quad\text{for sign }+,\qquad
 \frac{b_W^-(T)}{60W}\quad\text{for sign }- .
\end{equation}
For $K,C_\pm$ as in Lemmas~\ref{lem:local-depth} and~\ref{lem:portion-bound}, the least integer factors for the crossing bounds in Appendix~\ref{app:geo} are $42$ and $60$.
Pass the rest to $w/2$ unless $w=s(T)$, when it forms a $+$ \emph{base}, marked if $w>1$.

\begin{lemma}\label{lem:portion-bound}
Portions are nonnegative and sum to one per copy. Consider scale-$w$ spans of $T$
with positive signed gap, excluding marked bases as above.

\noindent\textup{(a)} For gap at most $w/2$ the total weight is at most $42w$, so $b_w^+(T)+b_w^-(T)\le42w$.

\noindent\textup{(b)} Vertical crossings of sign $+$ with gap at most $w/2$ weigh at most $C_+w=4.8w$.

\noindent\textup{(c)} Horizontal crossings of sign $-$ with gap below $6w/5$ and levels in any
one interval of length $w/2$ weigh at most $C_-w=8.12w$.
\end{lemma}
Each crossing $R$ in (b) or (c) whose transfer depends on $S$ covers one of two fixed points
(Figure~\ref{fig:multiplicity}). Depth thus bounds how often $S$ contributes (Appendix~\ref{app:geo}).

\subsubsection{Candidates and greedy order}\label{sub:choose}
Test shifts at midpoints of the $10^{-4}$ grid from the first to the last band endpoint of nonzero portions.
All band and ordering boundaries lie on this grid. For each $T,w$ combine the admitted portions
into a candidate $i=(T,w)$ of their common sign $e_i$. Divide their weight by $w$ to get $p_i$.
Skip zero weights. At most two consecutive scales qualify since $0.4/0.1001<4$.

\proofpart{Order.}
Choose $\ell_i\in\{w,2w\}$ with $0.1\ell_i<|u-\sigma(T)|<0.2\ell_i$.
Use increasing key $\ell_i$ for $+$ and $2\ell_i$ for $-$, putting $+$ first at ties.
This delays negative candidates to limit later vertical crossings.
Group by key and sign. Within each group sort by increasing left edge for $+$ or bottom edge for $-$, then by scale.

\proofpart{Blocking cost.}
Start $\lambda_i$ at $p_i$. For each $W\ge16w$ sum relevant portions with a corner or
mark in $T$ once each. Add both span sums, divide by $W$ and add to $\lambda_i$.

For each later $j=(S,W)$ with $W<16w$, add $p_j$ if $S=T$ or either contains a corner of the other.
Otherwise, if $T$ contains a mark of the base in $j$, add that base's weight divided by $W$.
Finally add $L_+=4C_++5C_-$ or $L_-=2C_++4C_-$ according to $i$'s sign, plus $C_++C_-$ if $\ell_i=w$.
The coefficients count possible later scales for crossings of each sign (Appendix~\ref{app:geo}).

\begin{lemma}\label{lem:blocked}
Candidate $i$ and all later candidates meeting it weigh at most $\lambda_i$ in total.
Each such later scale $W<16w$ satisfies $w/8\le W\le8w$.
\end{lemma}

\subsubsection{Choosing the shift and cutoff}\label{sub:score}
Choose the shift maximizing $\operatorname{score}(u)=\sum_i p_i(360-\lambda_i)$, a lower bound on the area under $\omega$ up to $360$.
Each term equals its candidate's contribution if $\lambda_i\le360$ and is negative otherwise.

\begin{lemma}\label{lem:average}
The mean score over the trial shifts exceeds $50r/D$.
\end{lemma}
A portion at scale $W$ qualifies over a length proportional to $W$, cancelling the division by $W$.
Appendix~\ref{app:geo} uses transfers to pay for distant spans and depth bounds for corners and marks.

For the best shift, sort by $\lambda_i$ and check prefix weights after ties to maximize $\omega(t)/t$.
Since $\lambda_i\ge L_->42$ and $\omega(z)\le z\omega(t)/t$,
\[
 50r/D<\operatorname{score}(u)\le\int_{42}^{360}\omega(z)\,dz\le\frac{360^2-42^2}{2}\,\frac{\omega(t)}{t}.
\]
A full scan thus selects at least $\omega(t)/t>r/(1279D)$ copies.
Stop at the first group boundary reaching $r/(1279D)$ to bound the work on earlier selections.

\examplepart{Figure~\ref{fig:example}}
Scales one and two give four constant scores per occupied level.
Comparing them gives an optimal shift near $0.3$. Only level zero qualifies, with key two at both scales.
The best cutoff $85.72$ keeps all $52$ copies of $\ex A,\ex C,\ex F$. Greedy takes one of each.

\examplepart{Figure~\ref{fig:witness}}
All seven copies have scale one and sign $+$.
For $2.2<u<2.4$ only $H_1,H_2$ qualify. Their overlap costs one unit.
For $0.2<u<0.4$ the disjoint $V_1,V_2$ score one higher and greedy takes both.
This is optimal since at most two qualify and each costs at least $1+L_+$.

\subsection{Running time of selection}\label{sec:impl}
Build the tables of Appendix~\ref{app:sweeps} once in $o(n)$ time. Sweeps compute levels and list corner pairs,
then mark pairs when available, in $O(r\log(2r)+rD)$ time. Deduplicate by counting sort.
Each pass (removal, transfers, scoring) starts with all available pairs. As $W$ decreases, retain pairs in $\mathcal R_W$ with level gap at most $W$.
Each point has $O(W)$ partners by Lemma~\ref{lem:local-depth} on two width-$W$ intervals.
The $O(rW+rB/\log(2B))$ per scale sums to $O(nB)$ since $\sum W<4D$ over $O(\log(2B))$ scales.

\proofpart{Scoring.}
Compute distant costs by suffix sums. Split bands at distance $0.2w$ to fix keys.
Record score changes at endpoints for candidates and on overlaps for pairs.
At larger scale $V$ all such pairs remain (gap below $0.8V$).
Test against $V,V/2,V/4,V/8$ including repeats by Lemma~\ref{lem:blocked}.
Prefix sums give all shifts' scores in $O(rD)$ time. Recompute costs for the best shift.

\proofpart{Selection.}
Filter by the best cutoff. For each $+$ group sweep by increasing right edge.
Insert earlier selections $S$ when $\min X_S\le\max X_T$ for target $T$.
A lazy segment tree on local $y$-ranks stores the greatest right edge covering each rank, initially $-\infty$.
Discard $T$ if the maximum on $Y_T$ reaches $\min X_T$.
In a fresh tree scan survivors by increasing left edge, accepting and inserting each disjoint copy.
Swap axes for $-$. Each of $O(D)$ groups revisits fewer than $r/(1279D)$ selections.
With at most $2r$ candidates, sorting and queries cost $O(r\log(2r))$.

\begin{proof}[Proof of Theorem~\ref{thm:main}]
Ranking preserves intersections, so we return disjoint rectangles in $O(nB)$ time.
For $\delta=2^{-16}$ Lemma~\ref{lem:reduction} gives
$\ALG\ge r/(1279D)\ge(1-15\delta)Q/1279\ge\OPT/1280$.
\end{proof}

\section{Fractional packing and rounding}\label{sec:fractional}
To prove Lemma~\ref{lem:reduction} we first approximate $Q$, then round the weights while controlling depth.

\subsection{Approximating the fractional optimum}\label{sub:fractional}
Chekuri and Quanrud~\cite[Theorem~1.3]{CQ} give a deterministic near-linear approximation scheme for intervals
with capacities at specified points. The randomized scheme of Chekuri, Har-Peled and Quanrud~\cite[Definition~2.8, Theorem~2.3]{CHQ}
handles all points in the plane but requires low union complexity. A grid of rectangles can have quadratically many holes.

Sweep with weights $w_R>0$ of total $U$. After each insertion restore weighted depth at most
$(1+\delta)\theta$ by removing groups of weight above $\theta$. A group consists of all active rectangles
at a point and weighs at most one in an optimal packing $x^*$. Survivors at any point were active together
when the last entered. Thus $x_R=w_R/((1+\delta)\theta)$ on survivors and zero elsewhere is feasible.

\proofpart{Initialization.}
Try $P=2,4,16,\ldots$ by squaring. Sweep with unit weights and $\theta=P/2$
until at least $n/P$ rectangles survive. Their depth is at most $P$, so $k_0=\max(1,n/P^2)\le Q$.
At most $2n/P$ groups leave, so at least $Q-2n/P$ rectangles survive.
Thus $P\ge3n/Q$ suffices and $n/k_0\le P^2\le(3n/Q)^4$.

\proofpart{Multiplicative weights~\cite{AHK}.}
Start with unit weights and guess $k=k_0$. Sweep all rectangles at $\theta=(1+2\delta)U/k$.
If the fraction $a$ of weight removed is at least $\delta$, multiply just the removed weights by $1-\delta$.
Otherwise record the packing and multiply $k$ by $1+\delta$.
Repeat until $k>n$ or $J=4\delta^{-3}\lceil\log_2(2n/k_0)\rceil$ phases have run.
Return the last recorded packing.

The guess must pass $Q$. While $k\le Q$, Jensen's inequality and $\sum_R x_R^*w_R\le U$ give
$\Phi=\log(U/k)-\sum_R(x_R^*/Q)\log w_R\ge\log(Q/k)\ge0$.
Recording a packing lowers $\Phi$ by $\log(1+\delta)\ge\delta/2$.
Otherwise $\log U$ drops by at least $a\delta$. The removed $x^*$-weight is at most $aU/\theta\le aQ/(1+2\delta)$,
so the weighted mean drops by at most $a(\delta+\delta^2)/(1+2\delta)$ using $-\log(1-\delta)\le\delta+\delta^2$.
Thus $\Phi$ drops by at least $a\delta^2/(1+2\delta)\ge\delta^3/2$, and initially $\Phi=\log(n/k_0)<J\delta^3/2$.

Each recorded packing weighs more than $(1-\delta)k/((1+\delta)(1+2\delta))$, keeping later guesses below $2Q$.
The last uses $k>Q/(1+\delta)$, giving weight $Z\ge(1-5\delta)Q$.
Appendix~\ref{app:pack} gives the $O_\delta(nB)$ time bound and a common $O_\delta(B)$-bit denominator.

\examplepart{Figure~\ref{fig:example}}
For $\delta=1/16$ remove at the lowest maximizing rank when weighted depth exceeds
$(1+\delta)\theta$. The final weights are about $0.488$ per cycle member and $0.931$ for $\ex F$.

\subsection{Rounding the weights}\label{sub:copies}
Start with $\lfloor Ax_R\rfloor$ copies for $M=16/\delta^3$ and $A=\min\{\lfloor n/(\delta Z)\rfloor,10MB/\delta\}$.
If the first term is minimal ($A=28$ in Figure~\ref{fig:example}), $AZ\ge(1/\delta-1)n$, so $D\le A$ and $r\ge AZ-n\ge(1-2\delta)AZ$ suffice.
Otherwise let $\gamma_R=Ax_R-\lfloor Ax_R\rfloor$ and $\Gamma=\sum_R\gamma_R$. We choose which remainders to round up.

\proofpart{From points to prefixes.}
Recursively split distinct $x$-endpoints at their median, excluding it from both children.
Assign each positive remainder to the first split its rectangle meets.
Only the nodes on the search path of $x$ (at most $2B$) contribute at $(x,y)$.
At each node those reaching $x$ form a prefix by increasing left or decreasing right edge.
Sweep $y$ to keep the active members of each prefix.

\proofpart{One test per block.}
In each order start with one block of all ranks. Rebuild a block when its cumulative absolute
mass change reaches $\delta M$, including a neighbor if available when its mass falls below $M$.
If the resulting mass exceeds $3M$, split by prefix sum within one unit of half.
Each new block has mass in $[M,3M]$ (possibly less for a lone block), since changes total at most
$\delta M+1\le2\delta M$ per lifetime and at most $5M$ is rebuilt.

A test includes every rectangle ever active in its block during that lifetime.
Its mass differs from current active mass by at most $2\delta M$.
In each order insertions add at most $\Gamma$ and at most $2\Gamma/(\delta M)$ rebuilds contribute at most $6M$ each.
Both orders thus give test mass at most $26\Gamma/\delta$ in total.
Fix entries in more than $32/\delta^2$ tests at their floors, losing at most $\delta\Gamma$.

\proofpart{Rounding and repair.}
In a test of remaining mass $\mu$ allow $\lceil\mu+\delta M\rceil$ roundups.
Independent roundups with probabilities $\gamma_R$ give test counts $Y$ of variance at most $\mu$. Thus
\[
 \E\left[\#\text{roundups}-\sum_{\rm tests}\frac{(Y-\mu)^2}{4\delta M}\right]
 \ge (1-\delta)\Gamma-\frac{26\Gamma}{4\delta^2 M}\ge(1-2\delta)\Gamma .
\]
Fix bits by maximizing conditional expectation~\cite{Raghavan}, updating test means and variances.
Delete excess roundups. The penalty covers each test's deletions since $(Y-\mu)^2/(4\delta M)\ge Y-\mu-\delta M$.

\proofpart{Depth.}
The last block of a prefix allows at most $4M$ roundups. Each earlier block of mass $m\ge(1-2\delta)M$
allows at most $m+3\delta M+1\le(1+5\delta)m$. Thus a point of remainder mass $m$ has depth at most
$A-m+(1+5\delta)m+8MB\le(1+6\delta)A$. In total $(1-2\delta)AZ\le r\le AZ+n$.

\proofpart{Implementation.}
Store active masses in a prefix sum tree and eligible active ranks in an ordered set.
List all such ranks in rebuilt blocks. Otherwise record eligible insertions.
Beyond $32/\delta^2$ tests, discard and stop recording the entry in both orders but retain its mass.
With the common denominator, processing and repair take $O_\delta(nB)$ time for $O_\delta(n)$ blocks and records.

Merge duplicates, keeping one index and summing counts. Sweep rectangles of positive count,
listing those covering each lower left corner in $O_\delta(nB)$ time by the depth bound.
Check all sides and link each container to a proper subset. Cache each path's end and move copies there.
This keeps $r$ and cannot raise $D$. Thus $r/D\ge(1-10\delta)Z\ge(1-15\delta)Q$, proving Lemma~\ref{lem:reduction}.

\section{A lower bound on the running time}\label{sec:lower}
\begin{proof}[Proof of Theorem~\ref{thm:lower}]
Even an unordered output restricts left-to-right order.
Place unit squares at $(x_i,0)$ with $x_i=2\varphi(i)$ for a uniform permutation $\varphi$.
For factor $c$ and $m=\lceil n/(2c)\rceil$, $n/c\le\E[\ALG]\le m-1+n\Pr[\ALG\ge m]$.

Fix the random bits. A comparison path returning at least $m$ indices within $\ell$ steps fixes all
integer operations, addresses and output. For all real $x$ on this path, output pairs satisfy $|x_i-x_j|>1$.
Each connected component fixes the order of $m$ specified squares, allowing at most $n!/m!$ permutations.

Each path has at most $2^{O(n+\ell)}$ components by Ben-Or's lifting argument~\cite{BenOr}.
Introduce a variable per real operation. Encode $q=a/b$ by $qb=a$, $bb'=1$ and
$a<b$ by $(b-a)e^2=1$ with fresh variables.
Milnor's bound~\cite[Theorem~2]{Milnor} applies in $O(n+\ell)$ variables at degree at most three.
Projection cannot increase the count.

Summing over at most $3^\ell$ paths and averaging over the bits gives probability at most
$2^{O(n+\ell)}/m!=o(1)$ of returning $m$ or more indices within $\ell=\lfloor an\log n\rfloor$ steps
for sufficiently small $a>0$. Thus with probability at least $1/(2c)-o(1)$ the run takes longer,
so some input has expected time $\Omega(n\log n)$.
\end{proof}

\section{Conclusion and open problems}\label{sec:open}
Our $O(n\log n)$ bound is tight in this model. Can we estimate $\OPT$ faster?
Can we match this time for weighted MISR? Moving copies to a contained rectangle may lose nearly all their weight.

\section*{AI Disclosure}
ChatGPT assisted with algorithm design, proofs, exposition and verification code.
It also drew the figures.
Claude Opus and Gemini Carbon assisted with proof checking and numerical verification.

\pdfbookmark[1]{References}{bibliography}

\appendix
\section{Sweeps for fractional packing}\label{app:pack}
Fewer point queries let us use wider trees. Group consecutive $y$-ranks repeatedly in blocks of $F$,
allowing a short last block. Give even a lone leaf a parent. Along each interval's two boundary paths
record runs of fully covered children, recursing only on partial overlaps.
Stable counting sort groups records by node and run endpoints. Allocate lists only for keys that occur.
With deletion handles, updates cost $O(h_{\rm tree})$ for height $h_{\rm tree}$. A point query checks at most $F^2$ lists
per ancestor and reports each covering interval once.
A node maximizes child maxima (zero at leaves) plus offsets from active runs covering each child.
For integer depths bounded by $M$ with $F\log(2M)=o(B)$, tabulate run additions, child replacement and
a maximizing child and value for these $2F$ integers in $(M+1)^{2F}\mathrm{poly}(M,F)=n^{o(1)}$ time. Updates and descents cost $O(h_{\rm tree})$.

\proofpart{Time.}
Put $p=P$ in trials and $p=n/k$ in phases.
With $F=\max(2,\lceil p^{1/3}\rceil)$ the height is $h_{\rm tree}=O(B/\log(2p))$.
After initial sorting, updates cost $O(nh_{\rm tree})$ per sweep.
Reporting costs $O(n+(U/\theta)F^2h_{\rm tree})=O(nh_{\rm tree})$ since each rectangle leaves once and $U/\theta\le2n/p$.
These bounds sum to $O_\delta(nB)$ since $\log P$ doubles and $J=O_\delta(\log(2n/Q))$
with $p\ge n/(2Q)$ in phases.

Scale weights by $L=1$ in trials or $L=2^{bJ}$ in phases.
If $p<Fh_{\rm tree}$, then $F=O(\sqrt B)$. Use the exact tree, removing maximizing groups above
$(1+\delta)\theta$ in original units.
Since $\theta\le2p$, scaled depth even after insertion is at most $4pL$, with
$O_\delta(\log(2p))$ bits. Thus all tables together cost $n^{o(1)}$ time.

Otherwise buffer run updates in a difference array. Charge every visited node the absolute
update weight, even if it has no local run.
Above $\zeta=\delta\theta/(2h_{\rm tree})$ refresh in $O(F)$ time, children first.
Restore offsets by prefix sums, reset the counter and store the largest child estimate plus offset
and its leaf. At height $i$ the estimate is within $i\zeta$ of the maximum and exceeds the load
at its leaf by at most $i\zeta$. Indeed, starting from zero, each refresh inherits error at most
$(i-1)\zeta$ and local loads change by at most $\zeta$ before the next refresh.
Thus removing the group at the recorded leaf while the root estimate exceeds $(1+\delta/2)\theta$
meets both sweep requirements.
Total updates weigh $O(Uh_{\rm tree})$, so refreshes cost $O_\delta(FUh_{\rm tree}^2/\theta)=O_\delta(nh_{\rm tree})$.

The integers $Lw_R,LU,P^2Lk$ and scaled update totals use $O_\delta(B)$ bits
since $J=O_\delta(B)$ and each node sees changes of total absolute weight at most $2U$.
Cross multiplication suffices. Each survivor's $x_R$ equals $Lw_R$ times the same rational
$k/[(1+\delta)(1+2\delta)LU]$, giving the common denominator.

\section{Analysis of selection at bounded depth}\label{app:geo}
\begin{proof}[Proof of Lemma~\ref{lem:local-depth}]
If $2w>D/7$ use $D<14w$. Otherwise each survivor through a point in a cell tested at $2w$
ranks among the first $\tau+2\lfloor 2w/3200\rfloor-1$ by highest top or lowest bottom,
or removal was compulsory. Doubling this bound gives $8.0025w,6.0025w,5.0025w$
for cells, halves and outer quarters. Across a boundary cover length $w$ by a cell and a half,
and $w/2$ by a half and an outer quarter (take the smaller piece on the left at equality).
For $w=2$, two halves of depth at most ten suffice for length one.
For $w=1$, each level has depth at most six.
\end{proof}

\begin{proof}[Proof of Lemma~\ref{lem:exceptional}]
Let $I$ be a cell containing the successful test cell of an exception $H$.
Count vertical spans of $T$ with levels in $I$ at each witness for $T$ in $I$.
If all counts are below $\tau/2$, $X_H$ contains an extreme witness.

Indeed, otherwise $X_H$ lies between the extremes since it contains its own witness.
At the successful point take $\tau$ contacts meeting the top of $H$ if $y_H$ is below $T$,
or its bottom otherwise. Each spans $Y_T$ and reaches its own witness if crossing $T$,
or an endpoint of $X_T$ otherwise. Thus one of the nearest witnesses bracketing the point
(including equality) counts at least half.

Write $\sigma(T)=a+v$ in its cell $[a,a+h)$, $h=W/2$.
Here Lemma~\ref{lem:levels} bounds counts by $h-1$ and exceptions by $v$ per extreme.
Earlier exceptions, if any, lie in $[a-h+v,a)$. For test width $b$ take the largest dyadic
$q\le h$ with $v+q<h+b=\tau/2$. The suffix $[a-q,a)$ has counts at most $v+q$.

If $q\ge h-v$, the suffix contains every earlier exception level and, by nesting, the test since $q\ge b$.
Each earlier exception has a witness in every such suffix. Thus reaching any left extreme implies reaching
the rightmost of them, and similarly on the right. Together these account for at most $2(v+h)$ exceptions.

If $q<h-v$, maximality gives $2q\ge h+b-v>q+b$, so $q>b$.
Thus $q=h/2$, $b=h/4$ and $h/4\le v<h/2$.
The first quarter lies below $a-h+v$, so only the last quarter qualifies.
The test therefore fits in the suffix, whose two extremes add at most $2(v+h/2)$ exceptions.
Adding this term only for $v<h/2$ to $2v+2(v+h)$ gives at most $6h=3W$.
\end{proof}

\begin{proof}[Proof of Lemma~\ref{lem:portion-bound}]
Induct downwards. At $W=16w\le N$, (a) gives $b_W^++b_W^-\le42W$,
so the two transfers together fit the balance. The base receives the remaining weight.
Bases have sign $+$, so (c) counts none and (b) counts at most $3w$
by Lemma~\ref{lem:exceptional}, none at $w=1$.
If $16w>N$ there are no transfers.

Fix the crossings $R$ of $T$ in (b) or (c), fixing the interval in (c).
Use $d=+$ or $-$, respectively.
Every source $S$ in $b_W^d(R)$ also spans $T$ by nesting along the span and reverse nesting
across it. A mark outside $Y_R$ stays outside $Y_T$ in (b).
The $R$ levels span at most $W/32$. Each source is within $7W/16$ of its target,
so source levels span less than $W$, or less than $W/2$ for a fixed sign.
Noncrossing spans weigh at most $2KW$ counting each portion once, since each covers two corners of $T$
(Lemma~\ref{lem:local-depth}).
Changing the target to $T$ shifts the signed gap by at most $W/32$ in (b)
or strictly less than $3W/40$ in (c). Thus the gap stays positive and below $W/2$ or $6W/5$, respectively.
Crossing sources therefore have sign $d$ by Lemma~\ref{lem:levels}, and distinct crossing portions weigh at most $C_dW$ by induction.

\proofpart{Multiplicity.}
Pair a fixed coordinate in $T$ along the span with each transverse endpoint of $S$ inside $T$.
Every intermediate $R$ covers such a point by incomparability, giving one possible point for a noncrossing
and two for a crossing (Figure~\ref{fig:multiplicity}, \cite[Lemma~9]{Zerbib}, \cite[Lemma~13(b)]{GKRR}).
At each point (c) has at most $(K-3)w$ copies by Lemma~\ref{lem:local-depth},
since a positive transfer traces to a base at scale at least $W$, hence $2w\le W\le D/7$.

In (b) there are no crossings for $w=1$. Otherwise write $\sigma(T)=a+v$ as above with $h=w/2$.
Use this cell and, if needed, the preceding suffix of least dyadic width $q\ge h-v$. In each cell every $X_R$ through the point reaches
the nearest witness on one side or the other since it contains its own witness.
Lemma~\ref{lem:levels} gives at most $2v+2(v+q)<4h=2w$ copies as $q<2(h-v)$.

Counting each crossing source twice, the transfer rule bounds (b) and (c) per unit of $w$ by
\[
 3+2(2K+2C_+)/42<C_+,\qquad (K-3)(2K+2C_-)/60<C_- .
\]
Finally (a) follows from $2K+C_++C_-<42$ by the same corner count and (b),(c).
\end{proof}

\begin{proof}[Proof of Lemma~\ref{lem:blocked}]
For $j=(S,W)$ with $W\ge16w$ moving $u$ to $\sigma(T)$ changes normalized distance by at most $1/40$, so the portion is relevant.
If $T$ contains no corner or mark of the portion, $S$ spans $T$ on an axis
where both endpoints lie outside. Thus we count every distant neighbor.

For $W<16w$ the explicit charges cover repeats and corner pairs.
At a crossing, a later $+$ copy $S$ crosses $T$ vertically and a later $-$ copy crosses it horizontally.
Indeed, opposite signs straddle $u$ and equal signs in different groups put $S$ farther from $u$,
so Lemma~\ref{lem:levels} fixes the direction. Within a group the later start forces nesting on the sorting axis.

Equal signs give gap below $0.4W$. For opposite signs the gap is below $0.2(\ell_i+\ell_j)$.
In the latter case a later $+$ requires $\ell_j>2\ell_i$, hence $\ell_j\ge4\ell_i$, giving gap below $W/2$.
A later $-$ requires $2\ell_j\ge\ell_i$, giving gap below $6W/5$.
Its band has width below $W/2$, so Lemma~\ref{lem:portion-bound} bounds the remaining weight for that sign by $C_{e_j}$ per scale.

By key order and $\ell_j\le2W$, lower bounds on $W$ for later $(+,-)$ are
$(\ell_i/2,\ell_i/4)$ after $+$ and $(2\ell_i,\ell_i/2)$ after $-$.
Thus $w/8\le W\le8w$. This gives $(4,5)$ and $(2,4)$ scales for $\ell_i=2w$,
one more per sign for $\ell_i=w$, exactly as allowed.
\end{proof}

\begin{proof}[Proof of Lemma~\ref{lem:average}]
Integrate midpoint values in length units of $|\mathcal B|$.
A portion of mass $a$ at scale $W$ contributes $a/W$ over length $W$.
Thus $\sum_i p_i$ integrates to $r$. We bound the integral of $\sum_i p_i\lambda_i$ per unit of mass.

Distant spans cost $b_W^d(T)/W$ times the mass on $T$ at scales up to $W/16$.
This mass is the balance before the transfers at $W/16$, so the cost is $42$ or $60$ times
the corresponding transfer by \eqref{eq:portions}.

Expand each nearby product using each portion's weight divided by its scale. Split each product equally between two points,
charging each half to the portion that owns its point. For corner pairs use the two corners inside the
other copy~\cite[Lemma~2.7]{KZ}. For a repeated copy use two corners at the larger scale.
For $p_i^2$ use ordered pairs of portions, charging two corners of the first portion in each pair.
A marked crossing charged by the algorithm is vertical by the proof of Lemma~\ref{lem:blocked},
so both marks lie in $T$.
Distant point charges may instead be paid in full at every witnessing point.

\proofpart{One corner or mark costs less than $19.17$ per unit.}
Fix one point and measure its integrated cost in units of $a/(2W)$.
Since the source band has length $W$, this amounts to averaging the following charges over that band.
A target portion of mass $a'$ at $V\ge W$ contributes $a'W/V$ when eligible. For nearby $V<W$, the overlap occupies at most a fraction $V/W$ of the source interval.
We can therefore spread the charge over that interval at cost $a'$ whenever the bands overlap.
Distant charges contribute $2a'$ throughout, one extra $a'$ beyond this rule.

At a fixed shift $u$ the targets with $V\le 2^jW$ have total mass at most $K2^jW$ for $j\ge0$.
They contain the point and lie within $2^jW/2$ levels of $u$ (Lemma~\ref{lem:local-depth}, or use $D$ above $N$).
Indeed, eligible targets lie within $0.4V$, smaller nearby ones within $W/5+3W/10$,
and distant ones within $(0.426-0.075)W$ by relevance. Each target copy contributes at most one unit
and belongs to $\mathcal R_{2^jW}$ when $2^jW\le N$.
Since $V\le8W$ by Lemma~\ref{lem:blocked}, weighting these cumulative bounds for $j=0,1,2,3$
by $1/2,1/4,1/8,1/8$ gives each mass coefficient $\min(1,W/V)$ and total at most $5KW/2$.

The extra charge comes from $\mathcal R_w$ for $w=W/16$ and $16\le W\le D/7$.
Its levels span at most $0.351W<5.75w$, meeting at most seven width-$w$ cells.
If seven occur, the end pieces total less than $3w/4$. Either both fit half-cells or
one fits an outer quarter. By the proof of Lemma~\ref{lem:local-depth} the extra cost is at most
$[6(K-6)+(K-9)]w$ since $2(K-8)<(K-6)+(K-9)$.
For $w=2$ a single level has depth at most ten, and for $w=1$ at most six levels occur.
Restoring units gives $5K/4+(7K-45)/32<19.17$.

Each portion pays for four corners. Only bases carry marks. They pay less than $42$ for both marks and nothing for transfers.
The case $\ell_i=W$ occupies less than one third of each band, giving total cost per unit
\[
 4\cdot19.17+(C_++C_-)/3+\max\{L_++42,L_-+60\}<183.1.
\]
Scales above one with positive weight require $W\le D/7$ and negative signs require a source at $16W$.
Shifts thus range from at least $-0.4D/112$ to at most $D-1+0.4\max(1,D/7)$,
a length at most $297D/280$. The mean exceeds $(360-183.1)|\mathcal B|(280/297)\,r/D>50\,r/D$.
\end{proof}

\section{Implementation of selection at bounded depth}\label{app:sweeps}
\proofpart{Computing levels.}\label{sub:circuit}
An $x$-sweep can visit a copy before its vertical spans, so we record the sweep as a circuit.
For each active $T$ and $0\le m\le N$, track the count of active vertical spans below level $m$ and its running maximum.
On entry, $U$ adds $(\mathbf1_{\sigma(U)<m})_m$ to all active $T$ with $Y_T\subsetneq Y_U$.
Initialize $U$ by summing vectors of $S$ covering its lower left corner with $Y_U\subsetneq Y_S$.
On exit flush updates, read $v_U$, delete $U$ and undo its additions.
Each search depends only on strict vertical containers, so evaluate in topological order.

Batch additions in a priority search tree on bottom ranks. Each node of this balanced binary tree
keeps the highest top reaching it, routing other intervals by bottom rank.
Insert by displacing smaller tops and delete by promoting larger child tops along one path.
With $U$ absent, search the bottom range $Y_U$, testing boundary paths individually.
In a covered subtree update all if the root top is below $\max Y_U$.
Otherwise skip the root and descend. Each skipped root covers $(x,\max Y_U)$, so at most $D$ occur.

Summarize additions by sum and maximum prefix sum including zero.
Consecutive summaries combine coordinatewise as
$(a,b)\star(c,d)=(a+c,\max\{b,a+d\})$.
Apply to the resident interval and defer for descendants, passing pending summaries to nonempty children
in chronological order before descending or moving intervals with their states. Newcomers inherit nothing.
This uses $O(r\log(2r)+rD)$ gates including $O(1+\log N)$ per search.

Each gate takes constant time since vector length, magnitude and total variation are $O(B)$.
Flushing before moves keeps a common resident throughout each deferred sequence.
For that resident the summary subtracts the initial count from both the final count and the peak
during the sequence. All three counts are nondecreasing in $m$ in $[0,D]$, giving variation at most $2D$.
For large $n$ cut into blocks of length plus variation at most $L=\lfloor B/128\rfloor$.
Store length, first entry and signed unary differences in $3L+O(\log B)$ bits.
For addition or maximum refine both partitions together, split outputs (variation at most $2L$)
and merge adjacent blocks whenever possible. Only $O(1)$ remain since each disjoint adjacent pair exceeds the bound.
Tabulate the signed steps, block operations and entry access in $2^{6L}B^{O(1)}=o(n)$ time, using direct computation for bounded $n$.

\proofpart{Removal scales.}\label{sub:compute-removal}
For all remaining sweeps, group sorted events stably by cell or bucket.
Rank endpoints and queries locally so the trees together use $O(r)$ ranks per scale.
Use the tree of Appendix~\ref{app:pack} with $F=\max(2,\lfloor B^{1/5}\rfloor)$ and height $h_{\rm tree}=O(B/\log(2B))$.
Within a test cell, partial contacts meet just one horizontal edge of $H$ and give corner pairs. Full contacts meet both.
Testing $x$-ranks suffices by moving to the rightmost participating left edge.
For $k=\lfloor W/3200\rfloor>0$ split $X_H$ after every $k$th interior partial-contact endpoint.
For $k=0$ use singleton endpoints and the intervening gaps, ignoring nothing.
Counting sort endpoints by target and rank to locate each partial contact's first and last fully covered blocks.
Append it to the top or bottom list of each block in that range.
At most $k$ contacts per block are missed, each with an endpoint inside.
There are $O(r)$ blocks since either $k\ge W/6400$ or $W<3200$, with $O(rW)$ endpoints.
Each list has $O(W)$ entries by depth.

Sweep downward, inserting tops before queries and deleting at bottoms.
Query each block's maximum depth along $H$'s top. Tabulate child-range maxima including offsets
using $O(F\log(2D))=o(B)$ state bits.
Subtract top list size and $k$ from this maximum to obtain $g$.
At a maximizing rank at least $g$ full contacts occur, and everywhere at most $g+k$.
For $g\ge\tau$ save $\min Y_H$. Otherwise save the $(\tau-g)$th smallest bottom in the top list
if at most the $(\tau-g)$th largest top in the bottom list and both exist.
Thus both counts reach $\tau$. Counts $\tau+2k$ force success since each estimate loses at most $2k$.
Linear selection~\cite{BFPRT} and queries cost $O(rW+rh_{\rm tree})$ per scale.

\proofpart{Computing portions.}\label{sub:sums}
For $b_W^+(T)$ sweep downward by target bucket, keeping $S$ active on $Y_S$.
Each scale-$W$ portion of either sign enters $O(1)$ relevant buckets.
At $T$'s top count active weight with $\min X_S\le\max X_T$ minus that with $\max X_S<\min X_T$.
This counts each top contact once. Subtract nonspans (corner pairs) and excluded bases using retained pairs.
The same pairs give the distant corner and mark costs, once per relevant portion.
Exchange axes for $b_W^-$.

In base $420$, divisible by $42,60,2$, scale $N/2^i$ needs at most
$f_i=8(1+\log_2 N)(3/2)^i$ fractional digits.
The first four scales are integral. Thereafter \eqref{eq:portions} needs
$f_{i-1}+f_{i-4}+1+\log_2 N\le f_i$ digits since $2/3+(2/3)^4<7/8$.
For span sums alone scale by $P=420^{\lceil f_{\log_2 N}\rceil}$ and maintain prefix sums modulo $64NP$.
Lemma~\ref{lem:portion-bound} recovers corrected sums bounded by $42W$ before scaling.
Child residues need $O(F\log(NP))=o(B)$ bits since $1/5+\log_2(3/2)<1$.
Tabulate updates and prefix queries in $n^{o(1)}$ time.
Each event follows one tree path per endpoint, so the $O(r)$ events cost $O(rh_{\rm tree})$ per scale.
Weights and charges share denominator $100NP$, scores its square, so cross products use $O(B)$ bits.

\end{document}